\documentclass[aps,pre,groupedaddress,longbibliography]{revtex4-2}
\usepackage{amssymb, amsfonts, amsmath, amsthm, mathtools, mathrsfs}
\usepackage[usenames, dvipsnames]{xcolor}
\usepackage{braket}
\usepackage{array}
\usepackage{bigstrut}
\usepackage[colorlinks, linkcolor=blue, anchorcolor=red, citecolor=blue]{hyperref}
\usepackage{orcidlink}
\usepackage[T1]{fontenc}
\usepackage[utf8]{inputenc}
\usepackage{lmodern}
\usepackage[english]{babel}

\begin{document}
\bibliographystyle{unsrt}

\title{Open quantum systems with strong symmetries: Multiplicity-space reduction of steady states and spectra}

\author{Fei Liu\textsuperscript{1}\,\orcidlink{0000-0002-4396-2977}}\email{feiliu@buaa.edu.cn}
\author{Jiahao Zhou\textsuperscript{1}}
  \author{Jiayin Gu\textsuperscript{2}\,\orcidlink{0000-0002-9868-8186}}\email{gujiayin@njnu.edu.cn}
 \affiliation{\textsuperscript{\rm 1}School of Physics, Beihang University, Beijing 100083, China}
\affiliation{\textsuperscript{\rm 2}School of Physics and Technology, Nanjing Normal University, Nanjing 210023, China}
 \date{\today}

\begin{abstract}
Using group representation theory, we formulate an exact multiplicity-space reduction of the Lindblad dynamics for open quantum systems with strong symmetries, including non-Abelian symmetry groups. The operator space is decomposed into blocks, and the full Liouvillian is reduced to smaller Liouvillians acting on the corresponding multiplicity-space operator blocks for every pair of irreducible representations. This reduction yields the complete steady-state manifold and density matrix, provides the steady-state degeneracy formula, and clarifies when the previously established group-theoretic lower bound on steady-state degeneracy is not saturated: the extra degeneracy arises either from the kernels of the diagonal reduced Liouvillians with dimension larger than one, which produce additional steady states and intra-sector coherences, or from inter-sector zero modes, which produce persistent inter-sector coherences. The same block structure allows the Liouvillian spectrum to be assembled from the reduced Liouvillians, avoiding direct diagonalization of the full Liouvillian. We illustrate the framework with an exactly solvable two-qubit model with a strong $\mathbb{Z}_2$ symmetry
and a fully connected open quantum spin model with non-Abelian permutation symmetry.
%Combining group representation theory, we formulate multiplicity-space reduced equations for open quantum systems with strong symmetries. This formulation not only simplifies the analysis of the degenerate steady-state density matrix, but also clarifies when the previous group-theoretic lower bound on steady-state degeneracy is unsaturated: extra degeneracy stems from either higher-dimension diagonal multiplicity-space kernels or nonzero inter-sector coherences. Furthermore, it also reduces the computational cost for obtaining the full spectrum. We demonstrate the formulation on an exactly solvable two-qubit model with $\mathbb{Z}_2$ symmetry and a fully connected open spin model with permutation symmetry. %In the spin model, we identify a dihedral symmetry of the spectrum under symmetric rates, as well as its breaking for generic rates. Interestingly, the real parts of the spectrum preserve a reflection symmetry about a line parallel to the imaginary axis, independent of the specific rate values.  

\end{abstract}

\maketitle

\section{Introduction} 
\label{section1}

Over the past decade, strong symmetries of open quantum systems have attracted considerable theoretical attention~\cite{Buca2012,Albert2014,Manzano2014,Manzano2018a,SanchezMunoz2019,Lieu2020,Dutta2020,Zhang2020,Manzano2021a,Halati2022,Tindall2023,Dubois2023,Li2023,Cabot2024,Fazio2025,Gu2025,Gu2026,Lee2026,Li2025a}. A strong symmetry is a unitary operator that commutes with the Hamiltonian and every jump operator of the quantum master equation~\cite{Buca2012}. By contrast, a weak symmetry requires only the full Liouvillian (Lindblad generator) to be invariant under unitary conjugation~\cite{Baumgartner2008,Buca2012,Albert2014}. A strong symmetry group decomposes the Hilbert space into a direct sum of invariant symmetry sectors. This decomposition further implies that the operator space is a direct sum of symmetry blocks. The resulting blocks, labeled by pairs of irreducible-representation (irrep) labels, are therefore not mixed by the Liouvillian. In particular, there is at least one steady-state density matrix in each diagonal block~\cite{Buca2012}. This structure is relevant to many theoretical issues, such as strong-to-weak spontaneous symmetry breaking (SW-SSB)~\cite{Gu2025}, dissipative phase transitions~\cite{Cabot2024,Fazio2025,Lee2026}, non-ergodicity and Hilbert-space fragmentation~\cite{Li2023,Li2025a}, quantum error correction and quantum memory~\cite{Mirrahimi2014,Lieu2020,Dubois2023}, and nonequilibrium large deviations~\cite{Manzano2014,Manzano2018a,SanchezMunoz2019,Manzano2021a}. Very recently, multiple steady states associated with strong symmetries have also been observed in superconducting circuits~\cite{Li2025}.

In this paper, we examine the construction of the steady-state manifold and the computation of the full Liouvillian spectrum for open quantum systems with strong symmetries, especially those with non-Abelian symmetry groups. Two considerations motivate this work. First, although a general theory of multiple steady states in open quantum systems with symmetries has been established~\cite{Baumgartner2008,Albert2014}, an explicit construction for a given strong-symmetry class is still required. Zhang et al. established a lower bound on the steady-state degeneracy for open quantum systems with non-Abelian strong symmetries~\cite{Zhang2020}. Their proof builds on the result that the conserved-quantity space and the steady-state subspace have equal dimension~\cite{Albert2014}, with Schur's lemma used to identify the conserved quantities. However, as they explicitly pointed out, the representation-theoretic construction alone is insufficient even to determine whether this lower bound is saturated. A more direct approach is to analyze the Liouvillian itself. Second, recent studies emphasize the need to analyze Liouvillian spectral properties in individual blocks. For example, understanding dissipative freezing requires knowing whether off-diagonal blocks have vanishing spectral gaps~\cite{SanchezMunoz2019,Manzano2021a,Halati2022,Tindall2023}; similarly, large-deviation studies require the spectrum of the tilted Liouvillian in each diagonal block~\cite{Touchette2008,Manzano2014,Manzano2018a,Manzano2021a,Gu2026}. For a generic system, the matrix representation of the Liouvillian becomes exponentially large with the number of degrees of freedom, so computing the full spectrum by direct diagonalization is computationally demanding. By contrast, the block structure induced by strong symmetry suggests that the full spectrum can be constructed from the spectra of smaller blocks.
   
We therefore propose the following scheme: decompose the quantum master equation into a set of reduced equations that act independently on the multiplicity-space operator blocks, solve their steady states and spectra, and then combine these results appropriately to obtain the steady-state manifold and full spectrum of the system. Our starting point is the tensor-product decomposition induced by the strong symmetry: each sector factorizes into a tensor product of an irrep space and a multiplicity space, and the block structure of the quantum master equation follows from this decomposition. This tensor-product structure is familiar from decoherence-free subspace/subsystems (DFS)~\cite{Kempe2001} and noiseless subsystems (NS)~\cite{Knill2000}. We use it here within the irrep decomposition of a non-Abelian strong symmetry and retain all sector pairs.

This structure allows us to label the basis of the Hilbert space by the irrep label, the basis index of the irrep space, and the multiplicity index. By Schur's lemma, these reduced equations act on the multiplicity-space operator blocks rather than on the full blocks~\footnote{In the Abelian case, the irreps are one-dimensional, so the multiplicity spaces are isomorphic to the Hilbert-space sectors.}. Consequently, the sum of the squares of the irrep dimensions recovers the steady-state degeneracy lower bound derived by Zhang et al.~\cite{Zhang2020}. The numbers of zero modes of the reduced Liouvillians, and whether the steady-state coherences between different sectors are nonzero, determine whether this bound is saturated. Beyond these degeneracy results, the tensor-product decomposition also brings practical computational advantages. In contrast to generic quantum master equations, for an open quantum system with strong symmetries, the full spectrum is the union of the spectra of these reduced Liouvillians, with the corresponding multiplicities. Since the multiplicity-space operator blocks are much smaller than the full operator space, the computational cost for obtaining the full spectrum is substantially reduced.  
  
The remainder of this paper is organized as follows. In Sec.~\ref{section2}, we introduce strong symmetries and the irreducible decomposition for open quantum systems. Section~\ref{section3} derives the reduced Liouvillians acting on the multiplicity spaces. In Sec.~\ref{section4}, we construct steady-state density matrices and determine their degeneracy. Section~\ref{section5} reconstructs the full spectrum of the Liouvillian. Two illustrative examples, including a two-qubit model with strong $\mathbb{Z}_2$ symmetry and an open fully connected spin model with strong $S_N$ permutation symmetry, are presented in Sec.~\ref{section6}. Finally, Sec.~\ref{section7} concludes the paper.
 
\section{Strong symmetries and irreducible decomposition}
\label{section2}
We start from the density matrix $\rho(t)$ of an open quantum system. Under appropriate approximations, its dynamics is described by the quantum master equation~\cite{Davies1974,Lindblad1976,Gorini1976},
\begin{eqnarray}
\label{master_eq}
\partial_t\rho(t)&=&{\mathcal L}\rho(t)\nonumber \\
&=&-\mathrm{i}[H,\rho(t)]+\sum_{k=1}^K \left(L_k\rho(t) L_k^\dagger-\frac{1}{2}\left\{L_k^\dagger L_k,\rho(t)\right\}\right), 
\end{eqnarray}
where $\mathcal{L}$ is the Liouvillian, the reduced Planck constant $\hbar$ is set to 1, $H$ denotes the system Hamiltonian, and $L_k$ ($k=1,\dots,K$) are the jump operators. The system's Hilbert space is denoted by $\mathcal{H}$ and the space of bounded operators by $\mathcal{B}(\mathcal{H})\cong\mathcal{H}\otimes\mathcal{ H}^*$; the density matrix $\rho(t)\in \mathcal{B}(\mathcal{H})$. Throughout this paper, the Hilbert space is considered to be finite-dimensional. 

The open quantum system possesses a strong symmetry group $G$ if the unitary representation $R(g)$ on $\mathcal{H}$ satisfies $[R(g),H]=[R(g),L_k]=0$ for every $g\in G$ and every $k$~\cite{Buca2012,Zhang2020}. Since this representation is in general reducible, the Hilbert space decomposes into symmetry sectors: $\mathcal{H}=\bigoplus_\alpha \mathcal{H}_\alpha$ with
$\mathcal{H}_\alpha=\mathcal{V}_\alpha\otimes \mathcal{M}_\alpha$. Here, the irrep label $\alpha$ of the $G$ runs over the inequivalent irreps actually in the representation, $\mathcal{V}_\alpha$ is the representation space of irrep $\alpha$, with dimension $d_\alpha$~\footnote{For Abelian $G$, $d_\alpha=1$ and the irrep label reduces to the eigenvalues or quantum numbers of the symmetry group.}, and $\mathcal{M}_\alpha$ is the multiplicity space, with dimension $m_\alpha$; the multiplicity space accounts for equivalent copies of the same irrep.

By Schur's lemma, any operator that commutes with the representation must act as a scalar multiple of the identity on each irrep space~\cite{Hamermesh1962}. Hence, the fact that the Hamiltonian commutes with the unitary representation of the strong symmetry group implies that the Hamiltonian is block-diagonal, $H=\bigoplus_\alpha H_\alpha$. In particular, the Hamiltonian restricted to the $\alpha$-sector takes the form $H_\alpha=I_{\mathcal{ V}_\alpha}\otimes h_\alpha$, where $I_{\mathcal{V}_\alpha}$ is the identity operator on $\mathcal{V}_\alpha$, and $h_\alpha$ acts only on the multiplicity space $\mathcal{M}_\alpha$. Analogous expressions hold for the jump operators, e.g., $L_{k,\alpha}=I_{\mathcal{ V}_\alpha}\otimes l_{k,\alpha}$. This tensor-product form of $H_\alpha$ and $L_{k,\alpha}$ is familiar in the DFS theory~\cite{Kempe2001,Knill2000}. In the latter, the protected factor is the one on which the noise acts as the identity. In the present decomposition, this role is played by the irrep space $\mathcal{V}_\alpha$, while the reduced dynamics acts on the multiplicity space $\mathcal{M}_\alpha$, as we demonstrate below.

\section{Reduced Liouvillian on the multiplicity space}
\label{section3}

The Hilbert space decomposition induces a decomposition of the system's operator space as a direct sum of blocks: $\mathcal{ B}(\mathcal{H})=\bigoplus_{\alpha,\beta}\mathcal{B}_{\alpha\beta}$ and $\mathcal{ B}_{\alpha\beta}=(\mathcal{V}_\alpha\otimes \mathcal{V}_\beta^*)\otimes (\mathcal{M}_\alpha\otimes \mathcal{M}_\beta^*)$.
Owing to the strong symmetry, the Liouvillian $\mathcal{L}$ of the quantum master equation~(\ref{master_eq}) does not mix different blocks~\cite{Buca2012}. This implies that the Liouvillian is block-diagonal, $\mathcal{L}=\bigoplus_{\alpha,\beta}\mathcal{L}_{\alpha\beta}$, where $\mathcal{L}_{\alpha\beta}$ acting on an operator $\rho\in \mathcal{B}_{\alpha\beta}$ remains within the same block. Furthermore, the tensor-product forms of the Hamiltonian and jump operators on the sectors implies that $\mathcal{L}_{\alpha\beta}$ possesses a finer structure. This becomes evident if we introduce the strong-symmetry basis $|\alpha,i;\mu\rangle \equiv|\alpha,i\rangle\otimes |\alpha,\mu\rangle $ with orthonormal bases of the irrep space $\mathcal{V}_\alpha$ and the multiplicity space $\mathcal{M}_\alpha$, denoted as $|\alpha,i\rangle$ and $|\alpha,\mu\rangle$, respectively, with the basis index $i=1,\dots,d_\alpha$ and multiplicity index $\mu=1,\dots,m_\alpha$. A straightforward algebra yields 
\begin{eqnarray}
\label{generator_decompsition}
\mathcal{L}\left(|\alpha,i\rangle\langle \beta, j|\otimes |\alpha,\mu\rangle \langle \beta,\nu|\right)=
|\alpha,i\rangle\langle \beta, j|\otimes 	\mathcal{L}_{\alpha\beta}^{\rm mult}
\left(|\alpha,\mu\rangle\langle \beta ,\nu|\right),
\end{eqnarray}
where
\begin{eqnarray}
\label{reduced_generator}
\mathcal{L}_{\alpha\beta}^{\rm mult}(\sigma)
=-\mathrm{i}(h_\alpha\sigma-\sigma h_\beta)+\sum_{k=1}^K\left(
l_{k,\alpha}\sigma l^\dagger_{k,\beta}
-\frac{1}{2}l^\dagger_{k,\alpha} l_{k,\alpha}\sigma- \frac{1}{2}\sigma l^\dagger_{k,\beta} l_{k,\beta}\right), 
\end{eqnarray} 
and $\sigma$ and $\mathcal{L}^\mathrm{mult}_{\alpha\beta}(\sigma)$ belong to $\mathcal{M}_\alpha\otimes\mathcal{M}_\beta^*$. Thus, $\mathcal{L}_{\alpha\beta}=I_{\mathcal{V}_\alpha\otimes \mathcal{V}_\beta^*}\otimes \mathcal{L}^{\rm mult}_{\alpha\beta}$.

\begin{figure}
 \includegraphics[width=1\columnwidth]{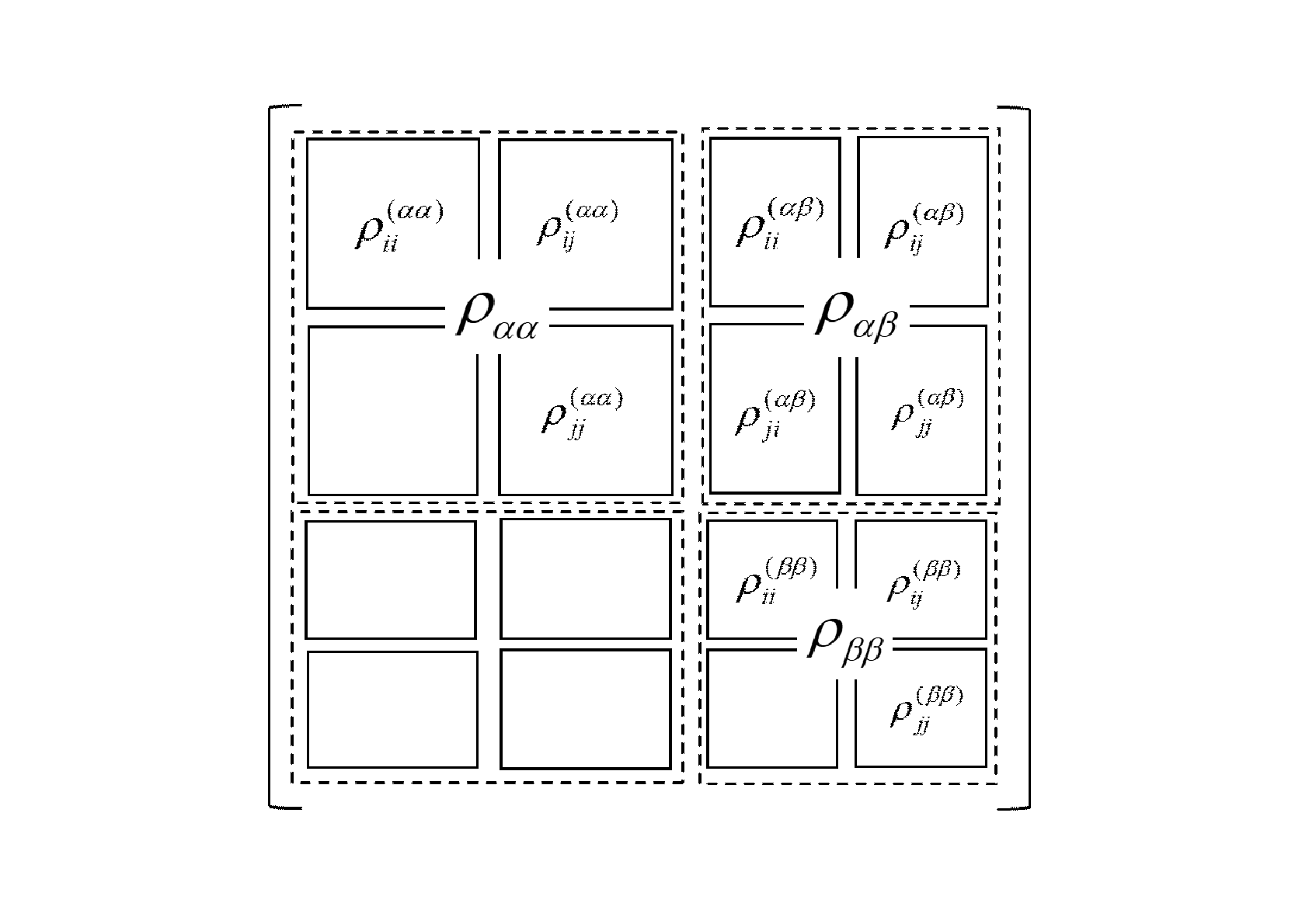}
\caption{Schematic of block and sub-block structure of a density matrix in the strong-symmetry basis. }
 \label{fig1}
 \end{figure}

We refer to the superoperator $\mathcal{L}^{\mathrm{mult}}_{\alpha\beta}$ defined in Eq.~(\ref{reduced_generator}) as the reduced Liouvillian. For $\alpha=\beta$, it is a standard Lindblad generator of the same form as Eq.~(\ref{master_eq}), except that $h_\alpha$, $l_{k,\alpha}$, and $l^\dagger_{k,\alpha}$ acting on the multiplicity space $\mathcal{M}_\alpha$ replace $H$, $L_k$, and $L_k^\dagger$ on the system's Hilbert space, respectively. For $\alpha\neq\beta$, $\mathcal{L}^\mathrm{mult}_{\alpha\beta}$ is not a standard Lindblad generator but rather the generator of inter-sector coherences. This can be seen as follows. In the chosen basis, the density matrix $\rho(t)$ has the decomposition
\begin{eqnarray}
\label{density_matrix_decompos}
\rho(t)=\sum_{\alpha,\beta}\rho_{\alpha\beta}(t)=\sum_{\alpha,\beta}\sum_{i=1}^{d_\alpha} \sum_{j=1}^{d_\beta} |\alpha,i\rangle\langle \beta,j|
\otimes \rho^{(\alpha\beta)}_{ij}(t).
\end{eqnarray}
We refer to $\rho^{(\alpha\beta)}_{ij}\in\mathcal{M}_\alpha\otimes \mathcal{M}_\beta^*$ as a sub-block of $\rho^{(\alpha\beta)}\in\mathcal{B}_{\alpha\beta}$. Physically, the component with $\alpha=\beta$ and $i\neq j$ describes intra-sector coherences, whereas those with $\alpha\neq \beta$ describe inter-sector coherences~\cite{Albert2014}. Figure~\ref{fig1} schematically depicts this structure of the density matrix. Substituting Eq.~(\ref{density_matrix_decompos}) into Eq.~(\ref{master_eq}) and using Eq.~(\ref{generator_decompsition}), we obtain the reduced equations for the sub-blocks as follows:  
\begin{eqnarray}
\label{subblock_dynamics}
	\partial_t\rho^{(\alpha \beta)}_{ij}(t) =\mathcal{L}^{\rm mult}_{\alpha\beta} \rho^{(\alpha \beta)}_{ij}(t).
\end{eqnarray} 
Note that the reduced Liouvillian $\mathcal{L}^{\rm mult}_{\alpha\beta}$ depends only on the sector pair $(\alpha,\beta)$, not on the irrep basis indices $i$ and $j$. We call it diagonal when $\alpha=\beta$ and off-diagonal otherwise.  

\section{Steady-state density matrix and degeneracy} 
\label{section4}
  
The steady states of the Liouvillian are elements of $\ker\mathcal{L}$. Equation~(\ref{subblock_dynamics}) provides an explicit method for constructing these states and determining the steady-state degeneracy $D$, i.e., the dimension of $\ker\mathcal L$. For each sector pair $(\alpha,\beta)$, define
\begin{eqnarray}
\label{dim_ker_multiplicity_spac}
n_{\alpha\beta}=\dim\ker\mathcal{L}^{\rm mult}_{\alpha\beta} 
\end{eqnarray}
and let $\{\sigma_{\alpha\beta}^{(r)}\}_{r=1}^{n_{\alpha\beta}}$ be a basis of
the kernel of the reduced Liouvillian, i.e.,
\begin{eqnarray}
\label{ker_multiplicity_spac}
\mathcal{L}^{\rm mult}_{\alpha\beta}\left(\sigma_{\alpha\beta}^{(r)}\right)=0. 
\end{eqnarray}
Each right zero mode satisfying Eq.~(\ref{ker_multiplicity_spac}) can be lifted to
a steady state of the Liouvillian through 
\begin{eqnarray}
\label{basis_kerl_full_Liouvillian}
M^{(\alpha\beta,r)}_{ij}=|\alpha,i\rangle \langle \beta,j|\otimes
	\sigma_{\alpha\beta}^{(r)}.
\end{eqnarray}  
Their physical interpretations are clear: For positive semidefinite and normalized  $\sigma_{\alpha\alpha}^{(r)}$, $M^{(\alpha\alpha,r)}_{ii}$ is a steady-state density-matrix component, while the remaining terms are inter- and intra-sector steady-state coherences for $\alpha\neq \beta$ and $\alpha=\beta$ with $i\neq j$, respectively~\cite{Albert2014}. Equation~(\ref{ker_multiplicity_spac}) implies that the inter-sector coherences depend on the multiplicity-space dynamics rather than by representation theory alone, since $h_\alpha,h_\beta,l_{k,\alpha},l_{k,\beta}$ and their adjoints enter the reduced Liouvillian.

The states in Eq.~(\ref{basis_kerl_full_Liouvillian}) form a linearly independent basis of $\ker{\mathcal{L}}$. Consequently, the steady-state degeneracy of the open quantum system with the strong symmetry group is   
\begin{eqnarray}
\label{dim_kerl_fullHspac}
	D=\sum_{\alpha,\beta} d_\alpha d_\beta\,n_{\alpha\beta}.
\end{eqnarray}
If $n_{\alpha\alpha}=1$ and $n_{\alpha\beta}=0$ for all $\alpha\neq\beta$, Eq.~(\ref{dim_kerl_fullHspac}) reduces to $D_{\mathrm g}=\sum_\alpha d_\alpha^2$, which is precisely the group-theoretic lower bound for the degeneracy established by Zhang {\it et al.}~\cite{Zhang2020}. This shows that $\ker\mathcal{L}^{\rm mult}_{\alpha\beta}$ determines whether the bound is saturated. For instance, if a hidden strong symmetry, a special weak symmetry acting on the multiplicity space $\mathcal{M}_\alpha$, or an accidental degeneracy is present, $n_{\alpha\alpha}$ may exceed $1$~\cite{Zhang2020,Tindall2023}. 

To explicitly obtain the steady-state density matrix, we still need the right zero modes of the adjoint Liouvillian $\mathcal{L}^\dagger$, where the adjoint is taken with respect to the Hilbert-Schmidt inner product. These also constitute independent conserved quantities of the system's operator space~\cite{Albert2014}. Because this argument is highly analogous to what we performed previously, only the final expressions are given, without detailed derivations. First, we define these modes as 
\begin{eqnarray}
	J^{(\alpha\beta,r)}_{ij}
	=|\alpha,i\rangle\langle \beta,j|
	\otimes \tau_{\alpha\beta}^{(r)},
\end{eqnarray}
where a basis $\tau_{\alpha\beta}^{(r)}$ of the kernel of the adjoint reduced Liouvillian satisfies 
\begin{eqnarray}
\label{left_zero_mode_eq}
\left(\mathcal{L}^{\rm mult}_{\alpha\beta}\right)^\dagger
\left(\tau_{\alpha\beta}^{(r)}\right)=0,
\end{eqnarray}
and
\begin{eqnarray}
\label{def_L_mult_adjoint}
({\mathcal L}^{\rm mult}_{\alpha\beta})^\dagger(\tau)
	=\mathrm{i}(h_\alpha\tau - \tau h_\beta)+\sum_{k=1}^K\left(l_{k,\alpha}^\dagger\,\tau\, l_{k,\beta}-\tfrac{1}{2}\,l_{k,\alpha}^\dagger l_{k,\alpha}\,\tau-\tfrac{1}{2}\,\tau\, l_{k,\beta}^\dagger l_{k,\beta}\right),
\end{eqnarray}
for $r=1,\cdots,n_{\alpha\beta}$. It is convenient to choose the right and left zero modes to be biorthogonal in the operator space:
\begin{eqnarray}
\label{biorhogonal_cond}
	{\rm Tr}\left[J^{(\alpha\beta,r)\dagger}_{ij}
	M^{(\alpha'\beta',r')}_{i'j'}\right]
	=\delta_{\alpha\alpha'}\delta_{\beta\beta'}	\delta_{ii'}\delta_{jj'}\delta_{rr'}.
\end{eqnarray}
This is equivalent to the condition ${\rm Tr}_{\mathcal{M}_\beta}\left[ \tau_{\alpha\beta}^{(r)\dagger} \sigma_{\alpha\beta}^{(r')} \right]=\delta_{rr'}$. Here, we specifically define the trace over the multiplicity space,   
\begin{eqnarray}
{\rm Tr}_{\mathcal{M}_\beta}[\cdots]=\sum_{\mu=1}^{m_\beta}\langle \beta,\mu|\cdots |\beta,\mu\rangle.
\end{eqnarray}

With these notations, and assuming that $\mathcal L$ possesses no nonzero purely imaginary eigenvalues (undamped oscillating coherences are absent)~\cite{Albert2014}, we can explicitly write the steady-state density matrix for an arbitrary initial density matrix $\rho_\mathrm{in}$ in the strong-symmetry basis as follows. 
\begin{eqnarray}
\label{steady_stat_dens_matrix}
\rho_{\rm ss}
% &=&\sum_{\alpha,\beta}\sum_{i,j=1}^{d_\alpha,d_\beta}\sum_{r=1}^{n_{\alpha\beta}}	{\rm Tr}[J^{(\alpha\beta,r)\dagger}_{ij}\rho_{\rm in}]\,	M^{(\alpha\beta,r)}_{ij}\\
%	&=& \sum_{\alpha,\beta}\sum_{r=1}^{n_{\alpha\beta}}\sum_{i,j} {\rm Tr}\{ |j\rangle_\beta\langle i|_\alpha\otimes \tau_{\alpha\beta}^{(r)\dagger}  \rho_{\rm in}\}\,  |i\rangle_\alpha\langle j|_\beta\otimes\sigma_{\alpha\beta}^{(r)},\\
&=&\sum_{\alpha,\beta}\sum_{r=1}^{n_{\alpha\beta}}\mathcal{ C}^{(r)}_{\alpha\beta} \otimes 
	\sigma_{\alpha\beta}^{(r)}. 
\end{eqnarray}
Here, the operator 
\begin{eqnarray}
	\label{inform_initial_stat}
	\mathcal{C}^{(r)}_{\alpha\beta}=\sum_{i=1}^{d_\alpha} \sum_{j=1}^{ d_\beta} {\rm Tr}\left[ |\beta,j\rangle\langle \alpha,i|
	\otimes \tau_{\alpha\beta}^{(r)\dagger}  \rho_{\rm in}\right]\,  |\alpha,i\rangle\langle \beta,j|
\end{eqnarray}
is an element of $\mathcal{V}_\alpha\otimes \mathcal{V}^*_\beta$. 

Equation~(\ref{steady_stat_dens_matrix}) shows that each term in the steady-state density matrix is a tensor product of an irrep-space operator and a multiplicity-space operator. This expression is also compatible with general steady-state structure of Albert and Jiang~\cite{Albert2014} (Eq. (4.1) therein). For fixed $(\alpha,\beta)$, when the zero mode is unique, there is only one such term, and it is a single product operator factorized between the irrep and multiplicity degrees of freedom. At first glance, the expression for $\mathcal{C}^{(r)}_{\alpha\beta} $ appears to involve the full initial state $\rho_{\rm in}$. This is not the case. The initial density matrix decomposes uniquely into sub-block components, 
\begin{eqnarray}
\label{initial_density_matrix_decompos}	
\rho_{\rm in}=\sum_{\alpha,\beta}\rho_{\alpha\beta,0}=\sum_{\alpha,\beta}\sum_{i=1}^{d_\alpha}\sum_{j=1}^{d_\beta}|\alpha,i\rangle\langle\beta, j|\otimes\rho_{ij,0}^{(\alpha\beta)},
\end{eqnarray}
which is the $t=0$ case of Eq.~(\ref{density_matrix_decompos}). Substituting this decomposition into Eq.~(\ref{inform_initial_stat}) and using the orthonormality of the irrep basis, we find that the trace term therein can be rewritten as ${\rm Tr}_{\mathcal{M}_\beta} \left[ \tau_{\alpha\beta}^{(r)\dagger} \rho^{(\alpha\beta)}_{ij,0}\right]$. Therefore, $\mathcal{C}^{(r)}_{\alpha\beta}$ depends only on the sub-block components $\rho_{ij,0}^{(\alpha\beta)}$ of the block  $\rho_{\alpha\beta, 0}$, not on the other blocks of $\rho_{\rm in}$; it carries information extracted from each sub-block component within the same block. Moreover, the coefficient of each $|\alpha,i\rangle\langle\beta,j|$ term is determined solely by the corresponding sub-block $\rho_{ij,0}^{(\alpha\beta)}$; different sub-blocks do not mix. In general, a generic initial state need not be factorized as $\rho^{(\alpha\beta)}_{ij,0}=c_{ij}\kappa_{\alpha\beta,0}$ for all $i$ and $j$, where $\kappa_{\alpha\beta,0}\in \mathcal{M}_\alpha\otimes\mathcal{M}_\beta^*$ and $c_{ij}$ are some coefficients. This contrasts markedly with the steady-state density matrix given in Eq.~(\ref{steady_stat_dens_matrix}) with specific $n_{\alpha\beta}=1$.

\section{Liouvillian spectrum} 
\label{section5}

The preceding construction of the $\ker\mathcal{L}$ can be adapted to the other nonzero eigenmodes of the Liouvillian. This enables us to obtain the full spectrum of the open quantum system. The spectrum governs the relaxation rates and oscillation frequencies as the quantum system approaches its steady state~\cite{Fazio2025}. Owing to the block-diagonal structure of the Liouvillian, we obtain 
\begin{eqnarray}
	\label{full_spectrum_set}
{\rm spec}(\mathcal{L})
	= \bigcup_{\alpha,\beta}
	{\rm spec}\bigl(\mathcal{L}_{\alpha\beta}\bigr).
\end{eqnarray}
Let $\lambda$ denote an eigenvalue within this spectrum, and let $m_{\alpha\beta}(\lambda)$ be the degeneracy of $\lambda$ in the reduced Liouvillian ${\mathcal L}^{\rm mult}_{\alpha\beta}$, with the convention that $m_{\alpha'\beta'}(\lambda)=0$ if
$\lambda\notin\mathrm{spec}(\mathcal{L}^{\rm mult}_{\alpha'\beta'})$. 
Because the spectrum of $\mathcal{L}_{\alpha\beta}$ consists of the spectrum of the reduced Liouvillian repeated $d_\alpha d_\beta$ times [Eq.~(\ref{generator_decompsition})], the degeneracy of $\lambda$ in $\mathcal{L}$ is then
\begin{eqnarray}
m_\mathcal{L}(\lambda)=\sum_{\alpha,\beta}
	d_\alpha d_\beta\,
	m_{\alpha\beta}(\lambda).
\label{full_spectrum_multiplicity}
\end{eqnarray}
For $\lambda=0$, this expression recovers Eq.~(\ref{dim_kerl_fullHspac}), since $m_{\alpha\beta}(0)$ coincides with $n_{\alpha\beta}$ defined in Eq.~(\ref{dim_ker_multiplicity_spac}).

From a practical perspective, Eq.~(\ref{full_spectrum_set}) substantially reduces the cost of computing the full spectrum. The Liouvillian $\mathcal{L}$ acts on the system's operator space of dimension $(\dim\mathcal{H})^2$, so its matrix representation has $(\dim\mathcal{H})^4$ matrix elements. In contrast, each ${\mathcal L}^{\rm mult}_{\alpha\beta}$ has a matrix representation with $(m_\alpha m_\beta)^2$ elements. Typically, the latter is far smaller than the former. Note that the total cost also depends on the number of sector pairs. We will illustrate the reduction with the fully connected spin model of Sec.~\ref{section6example2}.

\section{Two examples}
\label{section6}

\subsection{Two-qubit model with engineered dissipation}
\label{section6example1}

The first model is motivated by the trapped-ion open-system quantum simulator experiment, where engineered dissipation is used to dissipatively pump two qubits into a target entangled state~\cite{Barreiro2011}. The effective dynamics are governed by the Hamiltonian $H=\omega \sigma_2^x$, and a single jump operator $L=(1-\sigma_1^z\sigma_2^z)\sigma_2^x/2$, where $\sigma_i^x$ and $\sigma_i^z$ for $i=1,2$ are the Pauli operators of the $i$-th spin. The model has previously been used to demonstrate the conserved-quantity–steady-state correspondence and the existence of steady-state coherences~\cite{Albert2014}. We revisit it here as an exact, analytically solvable benchmark for verifying our general formulas.

This system possesses a strong symmetry operator $\sigma_1^z$, which generates a $\mathbb{Z}_2$ symmetry group. Because its eigenvalues are simply $\pm 1$, the Hilbert space of the two qubits decomposes into two sectors: ${\mathcal H}={\mathcal H}_{+1}\bigoplus {\mathcal H}_{-1}$, where ${\mathcal H}_{+1}=\mathrm{span}\{|0\rangle_1\}\otimes {\mathcal M}_2$ and ${\mathcal H}_{-1}=\mathrm{span}\{|1\rangle_1\}\otimes {\mathcal M}_2$ with multiplicity space ${\mathcal M}_2=\mathrm {span}\{|0\rangle_2, |1\rangle_2 \}$. That is, the two sectors share the same multiplicity space. In accordance with the previous notations, the irrep index $\alpha$ is $+1$ and $-1$, while $|+1,i=1\rangle=|0\rangle_1$ and  $|-1,i=1\rangle=|1\rangle_1$ respectively, with $d_{+1}=d_{-1}=1$. For the multiplicity space, $|\pm 1,\mu=1\rangle=|0\rangle_2$, $|\pm 1,\mu=2\rangle=|1\rangle_2$ with dimension $m_{+1}=m_{-1}=2$. Evidently, in this case the strong-symmetry basis reduces to the natural or computational basis. In addition, we also obtain the reduced Hamiltonian and jump operator on the multiplicity space as $h_\pm=\omega \sigma_2^x$, while $l_{+ 1}=\sigma_2^{-}$ and $l_{-1}=\sigma_2^{+}$, where $\sigma_2^\pm$ denote the raising and lowering Pauli operators of the qubit $2$.

Substituting these equations into Eq.~(\ref{ker_multiplicity_spac}), we can solve the right zero modes of the reduced Liouvillians:
\begin{eqnarray}
	\sigma_{+1+1}&=&\frac{1}{2}\left(I_2+\frac{4\omega}{1+8\omega^2}\sigma_2^y-
	\frac{1}{1+8\omega^2}\sigma_2^z \right)\nonumber\\
	\sigma_{-1-1}&=&\frac{1}{2}\left(I_2-\frac{4\omega}{1+8\omega^2}\sigma_2^y+
	\frac{1}{1+8\omega^2}\sigma_2^z \right)\\
	\sigma_{+1-1}&=&-\mathrm{i}\frac{1+8\omega^2}{2}\sigma_2^x-\frac{1}{2}\sigma_2^y-2\omega \sigma_2^z	\nonumber 
\end{eqnarray}
and $\sigma_{-1+1}=\sigma_{+1-1}^\dagger$. Hence, the mode is unique for each reduced Liouvillian~\footnote{Owing to the uniqueness, we omit the superscript index $(r)=(1)$ in the zero-mode definitions; see Eqs.~(\ref{ker_multiplicity_spac}) and~(\ref{left_zero_mode_eq})}. Similarly, we also obtain the right zero modes of the reduced adjoint Liouvillians by solving Eq.~(\ref{left_zero_mode_eq}) and have $\tau_{+1+1}=\tau_{-1-1}=I_2$ and 
\begin{eqnarray}
\tau_{+1-1}=-\tau_{-1+1}=-\frac{\mathrm{ i}}{1+8\omega^2}\sigma_2^x
\end{eqnarray}

Because of the nonzero inter-sector steady-state coherence, the steady-state degeneracy of the driven two-qubit system is $D=4$ instead of the lower bound $D_{\mathrm g}=2$. The spectrum is simple: the remaining three nonzero eigenvalues are $-1/2$ and $(-3\pm\sqrt{1-64\omega^2})/4$, each with degeneracy $4$~\footnote{Note that when $\omega=0$, the eigenvalue $-1/2$ has degeneracy 8; when $|\omega|=1/8$, the eigenvalue $-3/4$ has degeneracy 8.}. Lastly, the steady-state density matrix is 
\begin{eqnarray}
	\rho_{\rm ss}= (\rho^{(0)}_{00,00}+\rho^{(0)}_{01,01})|0 \rangle_1\langle 0|_1\otimes \sigma_{+1+1} +\frac{\mathrm{ i}}{1+8\omega^2}	(\rho^{(0)}_{00,11}+\rho^{(0)}_{01,10})
	|0\rangle_1\langle 1|_1\otimes \sigma_{+1-1} -\nonumber	\\ 
	\frac{\mathrm{ i}}{1+8\omega^2} (\rho^{(0)}_{10,01}+\rho^{(0)}_{11,00}) |1 \rangle_1\langle 0|_1\otimes \sigma_{-1+1} +(\rho^{(0)}_{10,10}+\rho^{(0)}_{11,11}) |1\rangle_1\langle 1|_1\otimes \sigma_{-1-1} 
\end{eqnarray}
Here, the initial density matrix is denoted as $\rho_{\rm in}=\sum_{i,j,i',j'=0}^1\rho^{(0)}_{ij,i'j'}|i\rangle_1 |j\rangle_2 \langle i'|_1\langle j'|_2 $.
 
\subsection{Fully connected quantum spin model}
\label{section6example2}

\begin{figure}
	\includegraphics[width=1\columnwidth]{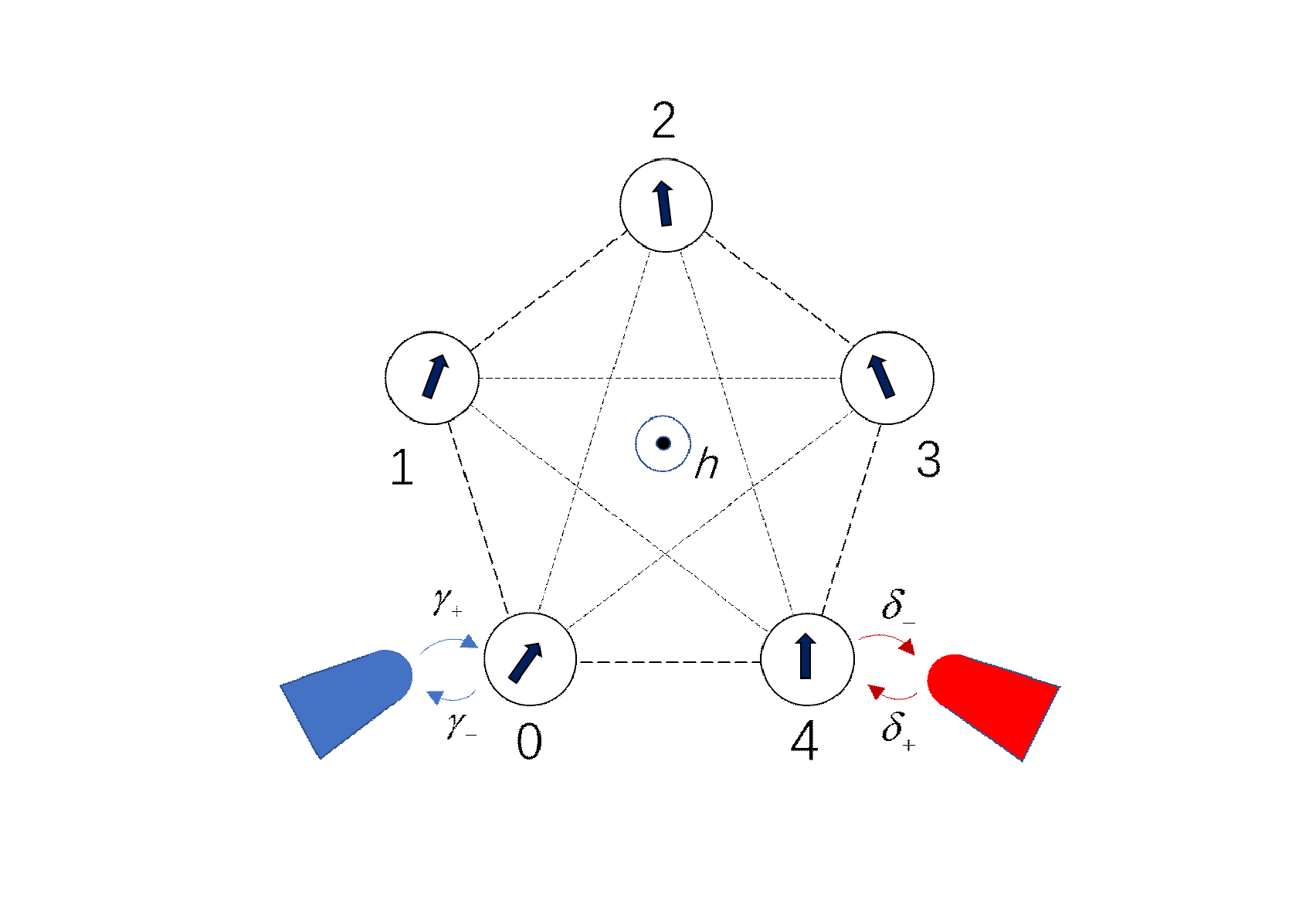}
\caption{Schematic of five spin-1/2 particles ($N=3$). The red and blue regions represent two independent environments coupled to terminal spin 0 and $4$, respectively.}
	\label{fig2}
\end{figure}

The quantum system consists of $N+2$ spin-$1/2$ particles~\cite{Manzano2014}. The spins interact via all-to-all coupling and the Hamiltonian is
\begin{eqnarray}
\label{Hamiltonian_quanspinmodel}
	H=B\sum_{i=0}^{N+1}\sigma_i^+\sigma_i^-
	+J\sum_{i<j}^{N+1}\left(\sigma_i^+\sigma_j^-+\sigma_i^-\sigma_j^+\right) \text{,}
\end{eqnarray}
where $B$ is the on-site energy, $J$ is the coupling strength, and $\sigma_i^\pm$ denote the raising and lowering Pauli operators of spin $i$ ($i=0,\dots,N+1$). The system is coupled to two separate environments through the two terminal spins, spin $0$ and spin $N+1$. The jump operators are set to be $L_1=\sqrt{\gamma_+}\sigma_0^+$, $L_2=\sqrt{\gamma_-}\sigma_0^-$, $L_3=\sqrt{\delta_+}\sigma_{N+1}^+$, and $L_4=\sqrt{\delta_-}\sigma_{N+1}^-$. Here $\gamma_+$ ($\gamma_-$) and $\delta_+$ ($\delta_-$) characterize incoherent excitation (relaxation) at the first and second terminal spins, respectively. Figure~\ref{fig2} shows a schematic of this quantum spin model for five spins. Owing to the uniform all-to-all spin interactions and environment coupling restricted to the terminal spins, this system possesses a strong symmetry group $S_N$, where $S_N$ is the symmetric group of permutations of the $N$ bulk spins~\cite{Manzano2014}.

Without dissipation, the closed model is the isotropic Lipkin-Meshkov-Glick (LMG) model~\cite{Lipkin1965,Pan1999,Ribeiro2007}. The present open spin model can also be viewed as a boundary-driven XX network. However, its all-to-all bulk coupling, unlike that of a generic nearest-neighbor chain~\cite{Znidaric2010,Znidaric2011},
preserves the full bulk permutation group $S_N$. Manzano and Hurtado used this strong symmetry to classify multiple steady states~\cite{Manzano2014}. Here, we perform the full non-Abelian $S_N$ irrep decomposition, construct the multiplicity-space reduced Liouvillians, and obtain the Liouvillian spectrum and the complete steady-state manifold of a five-spin system.

\subsubsection{Hilbert space decomposition and reduced Liouvillians}
Using Schur-Weyl duality~\cite{Fulton1991,Rowe2012,Jakubczyk2018}, the irrep decomposition of the Hilbert space for the $N+2$ spin-$1/2$ system with respect to the symmetric group $S_N$ is
\begin{eqnarray}
\label{HilbertdecompN+2}
{\mathcal H}_{N+2} %=\bigoplus_{\alpha} 4(2S_\alpha+1) {\mathcal R}_\alpha,
=\bigoplus_\alpha \mathcal{R}_\alpha\otimes\mathcal{M}_\alpha.
\end{eqnarray}
Here, $\alpha=(\alpha_1,\alpha_2)$ with $\alpha_1\ge \alpha_2\ge 0$ and $\alpha_1+\alpha_2=N$ is a Young partition with at most two rows. $\mathcal{R}_\alpha$ represents the irrep space of the symmetric group $S_N$. The dimension of the multiplicity space $\mathcal{M}_\alpha$ equals $ 4(2S_\alpha+1)$, where $S_\alpha=(\alpha_1-\alpha_2)/2$ denotes the total spin quantum number of the $N$ bulk spins. 

Consistent with this decomposition, we write the basis of the irrep $\mathcal R_\alpha$ as $|\alpha,i\rangle$, where $i=1,\cdots, d_\alpha$ labels the standard Young tableaux of partition $\alpha$ and the irrep dimension is 
\begin{eqnarray}
\label{irrepdim_symmetricgroup}
d_\alpha =\frac{\alpha_1-\alpha_2+1}{\alpha_1+1}\binom{N}{\alpha_2}.
\end{eqnarray}
For the multiplicity space ${\mathcal M}_\alpha$, its basis takes the explicit form $|\alpha,\mu\rangle=|S_\alpha,M\rangle|e_0\rangle|e_{N+1}\rangle$, where $\mu=1,\cdots,m_\alpha$. Here, $M=-S_\alpha,\dots,S_\alpha$ labels the magnetic quantum number, and $e_i\in\{0,1\}$ denotes the state of terminal spin $i$, with $i=0,N+1$. Accordingly, the dimension of the multiplicity space for sector $\alpha$ is $m_\alpha=4(2S_\alpha+1)$. The factor of $4$ accounts for the trivial action of the symmetric group on the terminal spins. Using this basis, we obtain the matrix representation of the reduced Hamiltonian acting on the multiplicity space $\mathcal M_\alpha$ as 
\begin{eqnarray}
h_\alpha&=&{\rm diag}\left( \left\{ {A}_4 +
	\left(B\frac{N}{2}-J\frac{N}{2}+S_	\alpha(S_\alpha+1)J-JM^2+BM\right){ I}_4\right\}_{M=-S_\alpha}^{+S_\alpha} \right)+\nonumber \\
	&&J{S_\alpha^-}\otimes {P}_4^+ +J{S_\alpha^+}\otimes {P}_4^-,
\end{eqnarray}
Here, 
\begin{eqnarray}
	&{A}_4=\begin{pmatrix}
		2B & 0 &0 & 0  \\
		0  & B &J & 0  \\
		0  & J &B & 0 \\
		0  & 0 &0 & 0  
	\end{pmatrix} \text{,}\,
	&{P}_4^+=\begin{pmatrix}
		0  & 1 &1 & 0  \\
		0  & 0 &0 & 1  \\
		0  & 0 &0 & 1 \\
		0  & 0 &0 & 0  
	\end{pmatrix} \text{,}\hspace{1cm}
\end{eqnarray}
${P}_4^-$ is the Hermitian conjugate of ${P}_4^+$, and $S^\pm_\alpha$ are the matrix representation of the spin-$S_\alpha$ raising and lowering operators. Analogously, the jump operators acting on the multiplicity space are $l_{1,\alpha} =\sqrt{\gamma_+}\sigma_{0,\alpha}^{+}$, $l_{2,\alpha}=\sqrt{\gamma_-}\sigma_{0,\alpha}^{-}$, $l_{3,\alpha}=\sqrt{\delta_+}\sigma_{N+1,\alpha}^{+}$, and $l_{4,\alpha}=\sqrt{\delta_-}\sigma_{N+1,\alpha}^{-}$, where we define 
\begin{eqnarray}
&\sigma_{0,\alpha}^{+}={ I}_{2S_\alpha+1}\otimes\begin{pmatrix}
		0  & 0 &1 & 0  \\
		0  & 0 &0 & 1  \\
		0  & 0 &0 & 0 \\
		0  & 0 &0 & 0  
	\end{pmatrix} \text{,}\,
	&\sigma_{N+1,\alpha}^+=I_{2S_\alpha+1}\otimes\begin{pmatrix}
		0  & 1 &0 & 0  \\
		0  & 0 &0 & 0  \\
		0  & 0 &0 & 1 \\
		0  & 0 &0 & 0  
	\end{pmatrix} \text{,}\hspace{1cm}
\end{eqnarray}
and $\sigma_{0,\alpha}^{-}$ and $\sigma_{N+1,\alpha}^-$ are their Hermitian conjugates, respectively. These expressions follow by separating the Hamiltonian~(\ref{Hamiltonian_quanspinmodel}) into bulk, terminal, and bulk-terminal parts and computing matrix elements within the multiplicity space basis; the reduced jump operators follow directly from their action on the terminal spins only.

\subsubsection{Liouvillian spectrum}

\begin{figure}
\includegraphics[width=1\columnwidth]{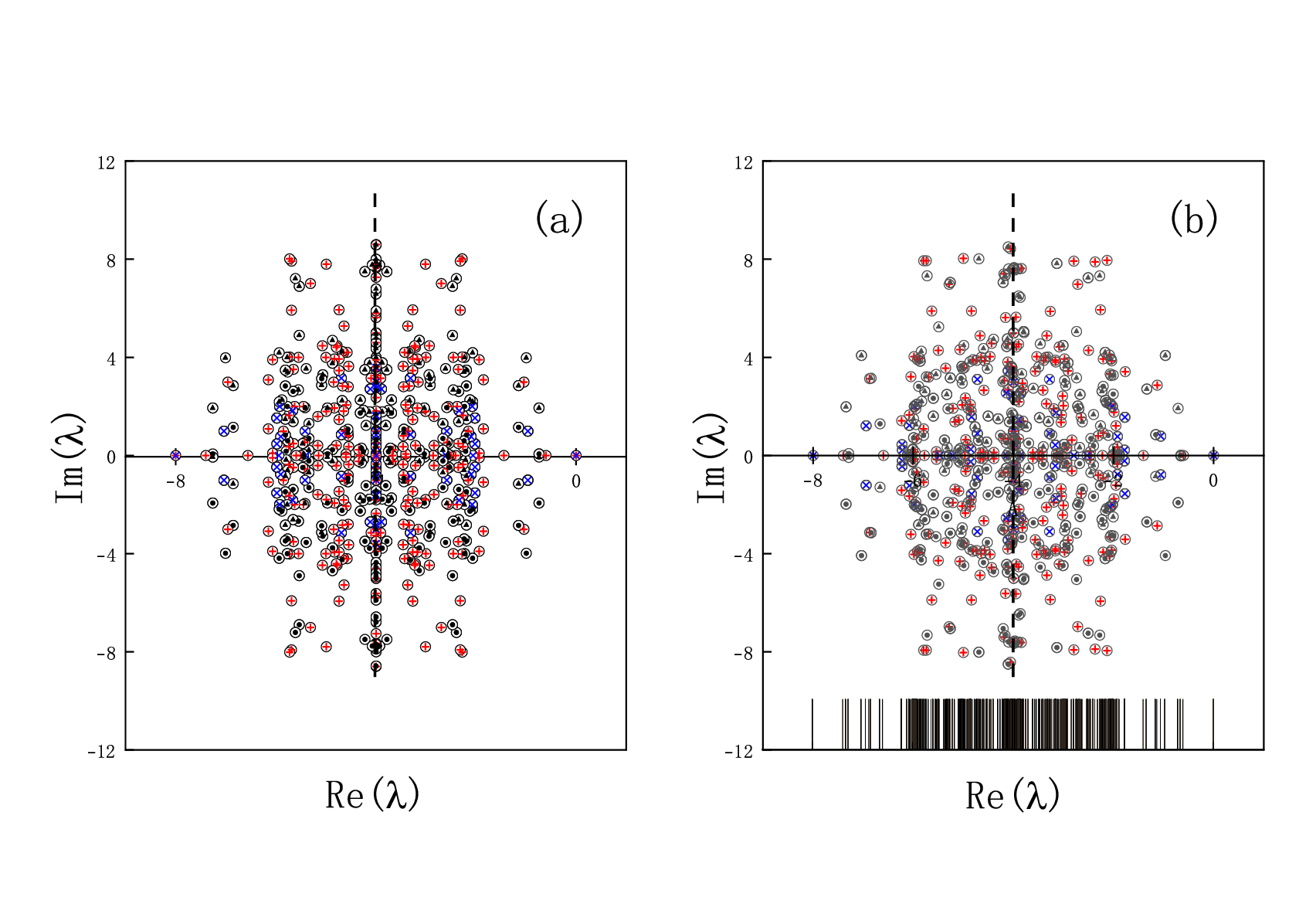}
	\caption{Red plus symbols and blue crosses denote the spectra of diagonal reduced Liouvillians for the sector pairs $((3,0),(3,0))$ and $((2,1),(2,1))$, respectively. Bold dots and solid triangles denote the spectra of the off-diagonal reduced Liouvillians for sector pairs $((3,0),(2,1))$ and $((2,1),(3,0))$, respectively. Note that these two off-diagonal spectra form a complex-conjugate pair, as follows from Eq.~(\ref{reduced_generator}). Large open circles denote the full spectrum obtained via direct numerical diagonalization of the Liouvillian in the computational basis. The thin vertical line parallel to the imaginary axis lies at $\operatorname{Re}(\lambda)=-\Gamma=-4$. Panel (a) uses $B=J=1$, $\gamma_+=\delta_-=3$, $\gamma_-=\delta_+=1$, while panel (b) uses $B=J=1$, $\gamma_+=3$, $\gamma_-=2$, $\delta_+=1$, and $\delta_-=2$. All parameters are expressed in a common frequency unit. Note that we intentionally choose the total rate sum to be identical in both panels: $2\Gamma=8$. The vertical ticks along the bottom of panel (b) denote the real parts of the corresponding full spectrum.
	}
	\label{fig3}
\end{figure}

We first use the open spin model with $N+2$ spin-$1/2$ particles to demonstrate that the Liouvillian spectrum can be assembled from the spectra of reduced Liouvillians, as stated in Eq.~(\ref{full_spectrum_set}). Following the Hilbert space decomposition~(\ref{HilbertdecompN+2}), the maximum dimension of the multiplicity operator space of the model scales as $16(N+1)^2$, whereas the dimension of the system's operator space scales as $4^{N+2}$. The computational cost for diagonalizing the former is therefore reduced substantially relative to the latter. Note that there are $\lfloor N/2\rfloor+1$ sectors. We do not address the thermodynamic limit or many-body questions in this paper, so we select five spins ($N=3$) for illustration. For this choice, two sectors appear: $\alpha=(3,0)$, and $(2,1)$, giving four reduced Liouvillians. For the sector $(3,0)$, the irrep dimension and multiplicity space dimension are $d_{(3,0)}=1$ and $m_{(3,0)}=16$, respectively; for the second sector $(2,1)$, these dimensions are $d_{(2,1)}=2$ and $m_{(2,1)}=8$, respectively. Figure~\ref{fig3} shows the four spectra for two parameter sets. The Liouvillian spectrum obtained via direct numerical diagonalization is also plotted for comparison. We see the agreement is excellent.  

We can read two pieces of information from Fig.~\ref{fig3}. First, zero modes appear only in the diagonal reduced Liouvillians and are unique. Therefore,
the degeneracy of the steady-state density matrix is $D=1\cdot 1^2+1\cdot 2^2=5$. That is, for the given parameters, the group-theoretic lower bound $D_{\mathrm{g}}$ is saturated~\cite{Zhang2020}~\footnote{For general $N$, if the zero modes appear $\mathit{only}$ in the diagonal reduced Liouvillians and are unique, the degeneracy equals $\binom{2N}{N}/(N+1)=(2N)!/[N!(N+1)!]$. }. In addition, we note that when the rates satisfy $\gamma_+=\delta_-$ and $\gamma_-=\delta_+$, referred to as symmetric rates in this paper, the spectrum exhibits exact reflection symmetry about the vertical line $\mathrm{Re}(\lambda)=-\Gamma$ with $\Gamma=(\gamma_++\gamma_-+\delta_++\delta_-)/2$; see panel (a) of Fig.~\ref{fig3}. This observation recalls PT-symmetric quantum Liouvillian systems, whose spectra possess dihedral symmetry in the complex plane~\cite{Prosen2012,Prosen2012a,Sa2023}. Indeed, for this case we can construct a unitary involution transform $\mathcal{P}_R\rho=ZR\rho R$ to establish the PT-symmetric identity 
\begin{eqnarray}
	\label{PTsymmetricidentitymaintext}
\mathcal{P}_R{\mathcal L'}\mathcal{P}_R=-\mathcal{L'}^\dagger
\end{eqnarray}
and $\mathcal{L'}=\mathcal{L}+\Gamma\mathcal I$~\cite{Prosen2012}, where $\mathcal I$ denotes the identity superoperator, $Z$ is the global $Z$-parity operator $Z=\prod_{i=0}^{N+1}\sigma_i^z$, and $R:\,0\leftrightarrow N+1$ exchanges the two terminal spins while leaving all bulk spins fixed. We omit the proof of Eq.~(\ref{PTsymmetricidentitymaintext}) here, as it is direct. For generic non-symmetric rates, the behavior changes: the spectrum breaks this dihedral symmetry, yet its real parts retain reflection symmetry about the same vertical line; see the vertical ticks along the bottom of panel (b). We emphasize that Eq.~(\ref{PTsymmetricidentitymaintext}) does not hold in this situation. In Appendix A, we explain that the spectrum at nonzero on-site energy can be obtained by a charge-dependent imaginary shift of the spectrum of the same system with $B=0$. In particular, the residual reflection symmetry for the real parts of the spectrum is closely related to a weak $U(1)$ symmetry of the open quantum spin model. 
 
\subsubsection{Steady-state density matrix}
As mentioned in the preceding subsection, the right zero modes appear only in the diagonal reduced Liouvillians and are unique for the given parameters. Therefore, according to Eq.~(\ref{steady_stat_dens_matrix}), the steady-state density matrix of the five-spin open system takes a simple form:  
\begin{eqnarray}
\label{ssdensitymatrix_spinmodel}
 \rho_{\mathrm{ss}}={\rm Tr}_{\mathcal{M} _{(3,0)}}\left[\rho^{(3,0)}_{11,0}\right]|(3,0),1\rangle\langle (3,0),1|\otimes\sigma_{(3,0)}+
 \sum_{i=1}^{2} \sum_{j=1}^2{\rm Tr}_{\mathcal{M}_{(2,1)}}\left[\rho^{(2,1)}_{ij,0}\right]|(2,1),i\rangle\langle (2,1),j|\otimes \sigma_{(2,1)}.
\end{eqnarray}
Here, we use the fact that the right zero modes of the adjoint reduced Liouvillian can be taken as identity operators. Since only diagonal sector pairs contribute in this case, we also omit one repeated sector label and write $\sigma_{\alpha}\equiv\sigma_{\alpha\alpha}^{(1)}$ and $\rho^{(\alpha)}_{ij,0}\equiv \rho^{(\alpha\alpha)}_{ij,0}$. Equation~(\ref{ssdensitymatrix_spinmodel}) contains no inter-sector terms. Hence, the inter-sector coherences vanish. In contrast, for the $((2,1),(2,1))$ block, the $i\neq j$ terms still remain, so the intra-sector coherences are generally nonzero. In addition, since $D=5$, the steady state is not unique. The coefficients of these operator tensor-products depend explicitly on the initial density matrix.

\begin{figure}
\includegraphics[width=1\columnwidth]{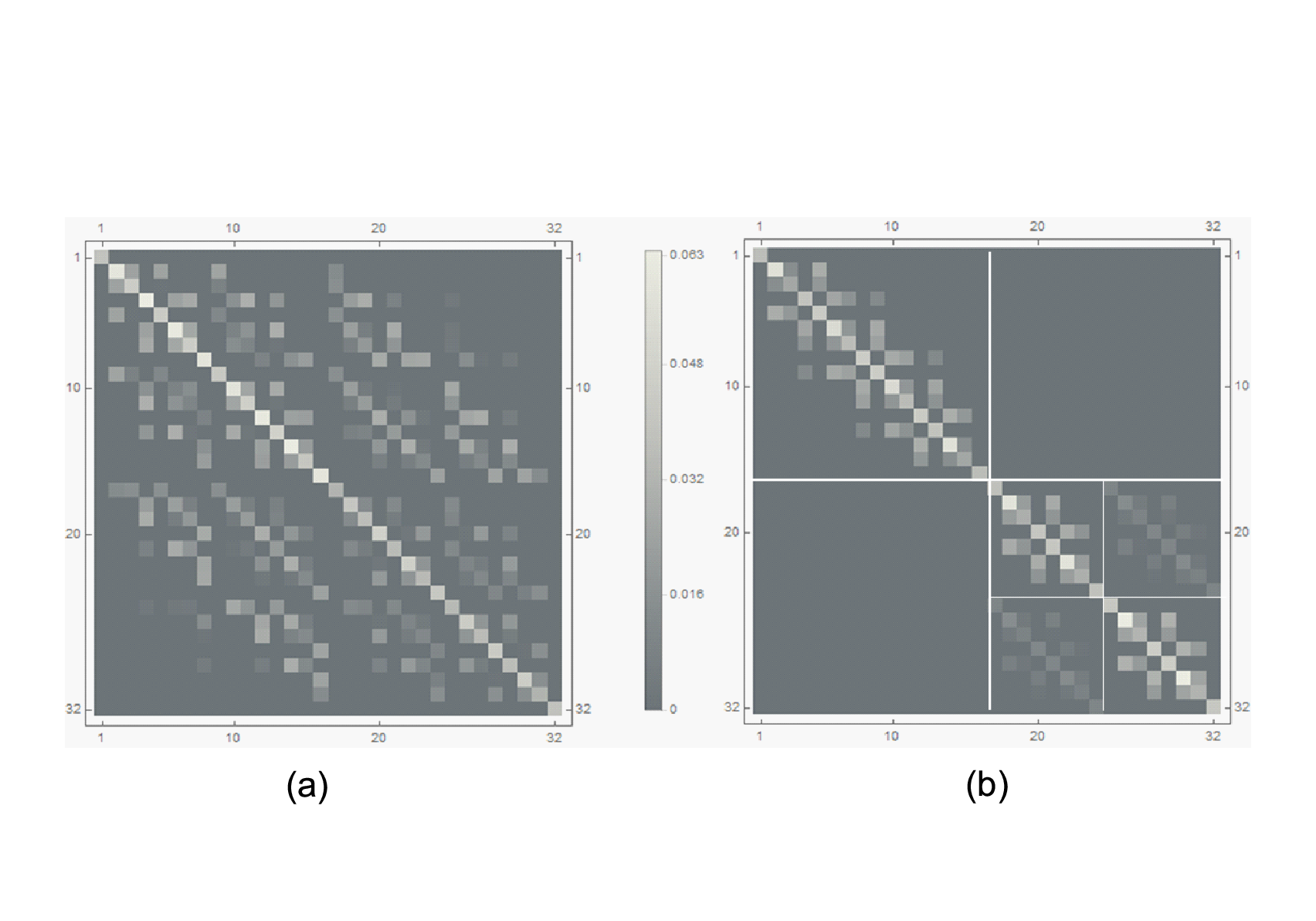}
\caption{Matrix representation (modulus of matrix elements) of the steady-state density matrix of the five-spin model in the computational basis (a) and the strong-symmetry basis (b). White lines in panel (b) mark the block and sub-block structure of the steady-state matrix. The matrix in panel (a) is obtained by direct numerical computation of the steady state from a random initial density matrix. Because $D=5$, different initial states generally yield different steady states; the state shown corresponds to this initial matrix. The matrix in panel (b) is obtained by transforming panel (a) into the strong-symmetry basis. The physical parameters are identical to those in Fig.~\ref{fig3}(a). For the same initial state, the steady-state density matrix obtained directly from Eq.~(\ref{ssdensitymatrix_spinmodel}) agrees with the matrix in panel (b) to numerical precision and is therefore not shown separately. }
\label{fig4}
\end{figure}

To verify these results, we adopt the parameters of Fig.~\ref{fig3} (a), and directly compute the steady-state density matrix in the computational basis by time-evolving the Liouvillian until convergence, starting from a random initial density matrix. The matrix is shown in Fig.~\ref{fig4} (a). Transforming this matrix into the strong-symmetry basis yields Fig.~\ref{fig4} (b). We see that the latter panel clearly displays the block and sub-block structure: the blocks corresponding to $\alpha\neq\beta$ vanish, while within each diagonal block, the sub-block structure predicted by Eq.~(\ref{ssdensitymatrix_spinmodel}) is retained. 
Furthermore, using the same initial density matrix, we can directly evaluate the right-hand side of Eq.~(\ref{ssdensitymatrix_spinmodel}). The resulting matrix agrees with the matrix in Fig.~\ref{fig4} (b) to numerical precision. Therefore, we do not show it separately.

\section{Conclusion}
\label{section7}
In this paper, we develop a general theory for the steady states and spectra of open quantum systems with strong symmetries, including non-Abelian symmetry groups. The central result is that the steady-state and spectral problems reduce to the multiplicity spaces of the irreps. By combining the symmetry-induced block decomposition of the operator space with Schur's lemma, we obtain the multiplicity-space reduced Liouvillians for all blocks, both diagonal and off-diagonal. This reduction yields the complete steady-state manifold, the steady-state density matrix, and the degeneracy formula. In general, the group-theoretic lower bound is not saturated. Additional degeneracy has two sources: a multiplicity-space kernel of dimension larger than one, which produces extra steady states and intra-sector coherences, and nonzero inter-sector zero modes, which produce persistent coherences between different symmetry sectors. The existence of cross-sector zero modes is a property of the multiplicity-space dynamics alone and does not follow from representation theory. The same block structure also organizes the full Liouvillian spectrum: the zero eigenvalue corresponds to the steady states, whereas the nonzero eigenvalues describe relaxation and oscillating coherences. This reduction is exact and does not rely on direct numerical diagonalization of the full Liouvillian.

As applications, we analyze two models. The driven two-qubit model provides an analytically solvable benchmark; its steady-state degeneracy $D=4$ exceeds the group-theoretic lower bound $D_{\mathrm g}=2$, with the extra degeneracy arising from an inter-sector zero mode and the associated inter-sector steady-state coherence. The fully connected quantum spin model demonstrates the treatment of non-Abelian $S_N$ symmetry. For the five-spin case, we assemble the Liouvillian spectrum from the reduced Liouvillians, obtain the steady-state density matrix, find that the steady-state degeneracy $D=5$ saturates the group-theoretic lower bound, and analyze the spectral symmetries in the presence of a nonzero on-site energy.

Building on the multiplicity-space reduction framework, two directions merit further study. The first is to apply it to experimentally relevant open quantum many-body systems, such as Rydberg atom arrays, superconducting quantum circuits, and trapped-ion systems. The second is to use the reduced spectra to investigate symmetry-resolved gap closing and dissipative critical behavior. We hope that these applications would clarify the practical scope of the framework in open many-body systems.  \\
\\
{\noindent\it Acknowledgments.}
The authors used DeepSeek-V4.1-Flash and GPT-6 Astra for language editing of the manuscript and for assistance in mathematical consistency checks. The authors take responsibility for the final manuscript. 

This work was supported by the National Natural Science Foundation of China under Grant No. 12075016 and No. 12505048.
  
\appendix
\section{Spectrum symmetry with nonzero on-site energy}
To analyze the reflection symmetry of the real parts of the spectrum about $\mathrm{Re}(\lambda)=-\Gamma$, we write the Liouvillian of the fully connected quantum spin model as 
\begin{eqnarray}
\label{generatorquantumspinmodel}
\mathcal L(B)=\mathcal{ L}_0-\mathrm{i}B\,\mathrm{ad}_Q,
\end{eqnarray}
where $\mathcal{L}_0\equiv\mathcal L(0)$,  $Q=\sum_{i=0}^{N+1}\sigma_i^+\sigma_i^-$ is the total excitation-number operator, and the adjoint representation $\mathrm{ad}_Q\rho\equiv[Q,\rho]$. Because spin excitations are removed and/or injected by the environments, the operator $Q$ is not a conserved quantity. However, we can demonstrate that the superoperator $\mathcal{U}=\exp[{-\mathrm{i}\phi\, \mathrm{ad}_Q}]$ is a weak $U(1)$ symmetry of the system's operator space, i.e., $\mathcal{U}^\dagger\mathcal{L}(B)\mathcal{U}=\mathcal{L}(B)$. Therefore, the operator space is decomposed into a direct sum of blocks $\mathcal{B}_q$, each spanned by the eigenmodes of $\mathrm{ad}_Q$ with eigenvalue $q$, and the Liouvillian $\mathcal{L}(B)$ does not mix different blocks. Because the eigenvalues of $Q$ are $0,1,\dots,N+2$, the value of $q$ is an integer between $-(N+2)$ and $N+2$; we refer to $q$ as the charge. 

Let $\lambda_{q}(B)$ denote the eigenvalues of the Liouvillian $\mathcal{L}(B)$ restricted to $\mathcal{B}_q$, and specifically denote $\lambda_{q}(0)$ by $\lambda_{0,q}$. Here we omit possible multiplicities for notation simplicity, which does not affect the arguments below. According to Eq.~(\ref{generatorquantumspinmodel}), we observe that $\lambda_{q}(B)$ equals its value at $B=0$, with only the imaginary part shifted by $-Bq$: 
\begin{eqnarray}
\label{shifteegienvalues}
\lambda_{q}(B)=\lambda_{0,q}-\mathrm{i}Bq.
\end{eqnarray} 
Equation~(\ref{shifteegienvalues}) implies $\mathrm{Re}\{\mathrm{spec}\,\mathcal {L}(B)\}= \mathrm{Re}\{ \mathrm{spec}\,\mathcal{L}_0\}$.
The spectrum of $\mathcal{L}_0$ is shown to possess dihedral symmetry for generic rates (Example 2 in Ref.~\cite{Prosen2012a}). Thus, for nonzero $B$ and generic rates, the real parts of the full spectrum are reflection-symmetric about $\mathrm{Re}(\lambda)=-\Gamma$. In addition, this equation shows that the decay rates of the open quantum spin model are independent of the on-site energy $B$, which only modifies the oscillation frequencies. We emphasize that Eq.~(\ref{shifteegienvalues}) does not by itself rule out dihedral symmetry at nonzero $B$. Indeed, the data in Fig.~\ref{fig3}(a) and (b) show preservation and breaking of this symmetry, respectively, so the presence or absence of dihedral symmetry depends on the structure of the rates.
 
Following Ref.~\cite{Prosen2012a}, we define $\mathcal{L'}_0=\mathcal{L}_0+\Gamma\mathcal I$ and a unitary involution transform $\mathcal{P}\rho=Y \rho X$, where $X=\prod_{i=0}^{N+1}\sigma_i^x$ and   $Y=\prod_{i=0}^{N+1}\sigma_i^y$ are the global spin-flip operators. That work established a PT-symmetric identity,
\begin{eqnarray}
\label{ProsenPTsymmetricidentity}
\mathcal{P}{\mathcal L'}_0\mathcal{P}=-\mathcal{L'}_0^\dagger.
\end{eqnarray} 
Importantly, Eq.~(\ref{ProsenPTsymmetricidentity}) fails for the Liouvillian $\mathcal{L}(B)$ when $B\neq 0$. An algebraic derivation gives $\mathcal{P}\mathrm{ad}_Q\mathcal{P}=-\mathrm{ad}_Q$. Hence, the superoperator $\mathcal{P}$ maps the $q$-block $\mathcal{B}_q$ to the $(-q)$-block $\mathcal{B}_{-q}$ for $q\neq 0$, while it leaves $\mathcal{B}_{0}$ invariant. Let $A$ be an eigenmode of $\mathcal{L}_{0}$ within the $q$-block, i.e., $\mathcal{L}'_{0}A=(\lambda_{0,q}+\Gamma) A$. This relation has an alternative but equivalent form:
\begin{eqnarray}
	\label{equivalenteigequatin}
\mathcal{P}\mathcal{L}'_{0}\mathcal{P}(\mathcal{P}A)=(\lambda_{0,q}+\Gamma) (\mathcal{P}A).
\end{eqnarray}
Using the PT-symmetric identity for $\mathcal{P}$ and noting $\mathcal{P}A\in \mathcal{B}_{-q}$, we conclude that $-(\lambda_{0,q}^*+\Gamma)$ is an eigenvalue of $\mathcal{L}'_{0}$ on the $(-q)$-block. From the definition of eigenvalues, we have $\tilde\lambda_{0,-q}=-\lambda_{0,q}^*-2\Gamma$. This result implies that both the pair formed by $\tilde\lambda_{0,0}$ and $\lambda_{0,0}$ in the same $q=0$ block, and the pair formed by $\lambda_{0,q}$ and $\tilde\lambda_{0,-q}$ in separate blocks with opposite $q$-values, form mirror-image pairs with identical imaginary parts. The eigenvalues of $\mathcal L_0$ always appear in complex-conjugate pairs as a consequence of Hermiticity preservation, providing the reflection symmetry about the real axis, while the $\mathcal P$-identity provides the reflection about $\operatorname{Re}\lambda=-\Gamma$. Together they give the dihedral symmetry of the spectrum of $\mathcal L_0$.

Now we impose the on-site energy $B$. For $q\neq 0$,  Eq.~(\ref{shifteegienvalues}) and $\tilde\lambda_{-q}(B)= \tilde\lambda_{0,-q}+\mathrm{i}Bq$ indicate that the imaginary parts of these two eigenvalues shift in opposite directions by $\mp \mathrm{i}Bq$. Therefore, for nonzero $B$ and generic non-symmetric rates, the real parts of the full spectrum remain reflection-symmetric about $\operatorname{Re}\lambda=-\Gamma$, whereas the full spectrum is no longer invariant under this reflection. For $q=0$, Eq.~(\ref{shifteegienvalues}) gives $\lambda_{0}(B)=\lambda_{0,0}$; that is, the eigenvalues in the $q=0$ block are $B$-independent, so their dihedral symmetry is preserved and does not contribute to this breaking.

\bibliography{RFsubmission20260912}

\begin{thebibliography}{10}

\bibitem{Buca2012}
Berislav Bu\v{c}a and Toma\v{z} Prosen.
\newblock A note on symmetry reductions of the lindblad equation: transport in
  constrained open spin chains.
\newblock {\em New J. Phys.}, 14(7):073007, July 2012.

\bibitem{Albert2014}
Victor~V. Albert and Liang Jiang.
\newblock Symmetries and conserved quantities in {L}indblad master equations.
\newblock {\em Phys. Rev. A}, 89:022118, Feb 2014.

\bibitem{Manzano2014}
Daniel Manzano and Pablo~I. Hurtado.
\newblock Symmetry and the thermodynamics of currents in open quantum systems.
\newblock {\em Phys. Rev. B}, 90:125138, Sep 2014.

\bibitem{Manzano2018a}
D.~Manzano and P.I. Hurtado.
\newblock Harnessing symmetry to control quantum transport.
\newblock {\em Advances in Physics}, 67(1):1--67, January 2018.

\bibitem{SanchezMunoz2019}
Carlos S\'anchez Mu\~noz, Berislav Bu\ifmmode~\check{c}\else \v{c}\fi{}a,
  Joseph Tindall, Alejandro Gonz\'alez-Tudela, Dieter Jaksch, and Diego Porras.
\newblock Symmetries and conservation laws in quantum trajectories: Dissipative
  freezing.
\newblock {\em Phys. Rev. A}, 100:042113, Oct 2019.

\bibitem{Lieu2020}
Simon Lieu, Ron Belyansky, Jeremy~T. Young, Rex Lundgren, Victor~V. Albert, and
  Alexey~V. Gorshkov.
\newblock Symmetry breaking and error correction in open quantum systems.
\newblock {\em Phys. Rev. Lett.}, 125:240405, Dec 2020.

\bibitem{Dutta2020}
Shovan Dutta and Nigel~R. Cooper.
\newblock Long-range coherence and multiple steady states in a lossy qubit
  array.
\newblock {\em Phys. Rev. Lett.}, 125:240404, Dec 2020.

\bibitem{Zhang2020}
Zh~Zhang, J~Tindall, J~Mur-Petit, D~Jaksch, and B~Bu\v{c}a.
\newblock Stationary state degeneracy of open quantum systems with
  non-{A}belian symmetries.
\newblock {\em J. Phys. A: Math. Theor.}, 53(21):215304, May 2020.

\bibitem{Manzano2021a}
D~Manzano, M~A Mart{\'i}nez-Garc{\'i}a, and P~I Hurtado.
\newblock Coupled activity-current fluctuations in open quantum systems under
  strong symmetries.
\newblock {\em New J. Phys.}, 23(7):073044, July 2021.

\bibitem{Halati2022}
Catalin-Mihai Halati, Ameneh Sheikhan, and Corinna Kollath.
\newblock Breaking strong symmetries in dissipative quantum systems: Bosonic
  atoms coupled to a cavity.
\newblock {\em Phys. Rev. Res.}, 4:L012015, Feb 2022.

\bibitem{Tindall2023}
Joseph Tindall, Dieter Jaksch, and Carlos~S{\'a}nchez Mu{\~n}oz.
\newblock {On the generality of symmetry breaking and dissipative freezing in
  quantum trajectories}.
\newblock {\em SciPost Phys. Core}, 6:004, 2023.

\bibitem{Dubois2023}
Jonathan Dubois, Ulf Saalmann, and Jan~Michael Rost.
\newblock Symmetry-induced decoherence-free subspaces.
\newblock {\em Phys. Rev. Res.}, 5:L012003, Jan 2023.

\bibitem{Li2023}
Yahui Li, Pablo Sala, and Frank Pollmann.
\newblock Hilbert space fragmentation in open quantum systems.
\newblock {\em Phys. Rev. Res.}, 5:043239, Dec 2023.

\bibitem{Cabot2024}
Albert Cabot, Federico Carollo, and Igor Lesanovsky.
\newblock Exploiting nonequilibrium phase transitions and strong symmetries for
  continuous measurement of collective observables.
\newblock {\em Phys. Rev. A}, 110:L060601, Dec 2024.

\bibitem{Fazio2025}
Rosario Fazio, Jonathan Keeling, Leonardo Mazza, and Marco Schir{\`o}.
\newblock {Many-body open quantum systems}.
\newblock {\em SciPost Phys. Lect. Notes}, page~99, 2025.

\bibitem{Gu2025}
Ding Gu, Zijian Wang, and Zhong Wang.
\newblock Spontaneous symmetry breaking in open quantum systems: Strong, weak,
  and strong-to-weak.
\newblock {\em Phys. Rev. B}, 112:245123, Dec 2025.

\bibitem{Gu2026}
Gu~Jiayin, Wang Hailong, Su~Shanhe, and Liu Fei.
\newblock Large-deviation functions of open quantum systems with strong
  symmetries.
\newblock {\em arXiv:2605.06244}, 2026.

\bibitem{Lee2026}
Jongjun~M. Lee, Myung-Joong Hwang, and Igor Boettcher.
\newblock Universality classes split by strong and weak symmetries.
\newblock {\em Phys. Rev. A}, 114:022469, Aug 2026.

\bibitem{Li2025a}
Yahui Li, Frank Pollmann, Nicholas Read, and Pablo Sala.
\newblock Highly entangled stationary states from strong symmetries.
\newblock {\em Phys. Rev. X}, 15:011068, Mar 2025.

\bibitem{Baumgartner2008}
Bernhard Baumgartner and Heide Narnhofer.
\newblock Analysis of quantum semigroups with {GKS}--{L}indblad generators:
  {II. General}.
\newblock {\em J. Phys. A: Math. Theor.}, 41(39):395303, sep 2008.

\bibitem{Mirrahimi2014}
Mazyar Mirrahimi, Zaki Leghtas, Victor~V Albert, Steven Touzard, Robert~J
  Schoelkopf, Liang Jiang, and Michel~H Devoret.
\newblock Dynamically protected cat-qubits: a new paradigm for universal
  quantum computation.
\newblock {\em New J. Phys.}, 16(4):045014, apr 2014.

\bibitem{Li2025}
Li~Li, Tong Liu, Xue-Yi Guo, He~Zhang, Silu Zhao, Zheng-An Wang, Zhongcheng
  Xiang, Xiaohui Song, Yu-Xiang Zhang, Kai Xu, Heng Fan, and Dongning Zheng.
\newblock Observation of multiple steady states with engineered dissipation.
\newblock {\em npj Quantum Information}, 11(1):2, January 2025.

\bibitem{Touchette2008}
Hugo Touchette.
\newblock The large deviation approach to statistical mechanics.
\newblock {\em Phys. Rep.}, 478(1-3):1--69, 2009.

\bibitem{Kempe2001}
J.~Kempe, D.~Bacon, D.~A. Lidar, and K.~B. Whaley.
\newblock Theory of decoherence-free fault-tolerant universal quantum
  computation.
\newblock {\em Phys. Rev. A}, 63:042307, Mar 2001.

\bibitem{Knill2000}
Emanuel Knill, Raymond Laflamme, and Lorenza Viola.
\newblock Theory of quantum error correction for general noise.
\newblock {\em Phys. Rev. Lett.}, 84:2525--2528, Mar 2000.

\bibitem{Note1}
In the Abelian case, the irreps are one-dimensional, so the multiplicity spaces
  are isomorphic to the Hilbert-space sectors.

\bibitem{Davies1974}
Edward~B. Davies.
\newblock Markovian master equations.
\newblock {\em Comm. Math. Phys.}, 39(2):91--110, 1974.

\bibitem{Lindblad1976}
G\"oran Lindblad.
\newblock On the generators of quantum dynamical semigroups.
\newblock {\em Comm. Math. Phys.}, 48(2):119--130, 1976.

\bibitem{Gorini1976}
Vittorio Gorini, Andrzej Kossakowski, and Ennackal Chandy~George Sudarshan.
\newblock Completely positive dynamical semigroups of {N}-level systems.
\newblock {\em J. Math. Phys.}, 17(5):821--825, 1976.

\bibitem{Note2}
For Abelian $G$, $d_\alpha =1$ and the irrep label reduces to the eigenvalues
  or quantum numbers of the symmetry group.

\bibitem{Hamermesh1962}
Morton Hamermesh.
\newblock {\em Group Theory and its Application to Physical Problems}.
\newblock Addison-Wesley, Reading, MA, 1962.
\newblock Reprinted by Dover, New York, 1989.

\bibitem{Barreiro2011}
Julio~T. Barreiro, Markus M\"{u}ller, Philipp Schindler, Daniel Nigg, Thomas
  Monz, Michael Chwalla, Markus Hennrich, Christian~F. Roos, Peter Zoller, and
  Rainer Blatt.
\newblock An open-system quantum simulator with trapped ions.
\newblock {\em Nature}, 470(7335):486--491, February 2011.

\bibitem{Note3}
Owing to the uniqueness, we omit the superscript index $(r)=(1)$ in the
  zero-mode definitions; see Eqs.~(\ref {ker_multiplicity_spac}) and~(\ref
  {left_zero_mode_eq}).

\bibitem{Note4}
Note that when $\omega =0$, the eigenvalue $-1/2$ has degeneracy 8; when
  $|\omega |=1/8$, the eigenvalue $-3/4$ has degeneracy 8.

\bibitem{Lipkin1965}
H.J. Lipkin, N.~Meshkov, and A.J. Glick.
\newblock Validity of many-body approximation methods for a solvable model:
  (i). exact solutions and perturbation theory.
\newblock {\em Nucl. Phys.}, 62(2):188--198, 1965.

\bibitem{Pan1999}
Feng Pan and J.P. Draayer.
\newblock Analytical solutions for the {LMG} model.
\newblock {\em Physics Letters B}, 451(1-2):1--10, April 1999.

\bibitem{Ribeiro2007}
Pedro Ribeiro, Julien Vidal, and R{\'e}my Mosseri.
\newblock Thermodynamical limit of the {L}ipkin-{M}eshkov-{G}lick model.
\newblock {\em Phys. Rev. Lett.}, 99:050402, Aug 2007.

\bibitem{Znidaric2010}
Marko \v{Z}nidari\v{c}.
\newblock A matrix product solution for a nonequilibrium steady state of an
  {XX} chain.
\newblock {\em J. Phys. A: Math. Theor.}, 43:415004, 2010.

\bibitem{Znidaric2011}
Marko {\ifmmode \check{Z}\else \v{Z}\fi{}}nidari{\ifmmode \check{c}\else
  \v{c}\fi{}}, Bojan {\ifmmode \check{Z}\else \v{Z}\fi{}}unkovi{\ifmmode
  \check{c}\else \v{c}\fi{}}, and Toma{\ifmmode \check{z}\else \v{z}\fi{}}
  Prosen.
\newblock Transport properties of a boundary-driven one-dimensional gas of
  spinless fermions.
\newblock {\em Phys. Rev. E}, 84:051115, Nov 2011.

\bibitem{Fulton1991}
William Fulton and Joe Harris.
\newblock {\em Representation Theory: A First Course}, volume 129 of {\em
  Graduate Texts in Mathematics}.
\newblock Springer-Verlag, New York, 1991.

\bibitem{Rowe2012}
D.~J. Rowe, M.~J. Carvalho, and J.~Repka.
\newblock Dual pairing of symmetry and dynamical groups in physics.
\newblock {\em Rev. Mod. Phys.}, 84:711--757, May 2012.

\bibitem{Jakubczyk2018}
Dorota Jakubczyk and Pawe{\l} Jakubczyk.
\newblock Combinatorial approach to the representation of the {S}chur-{W}eyl
  duality in one-dimensional spin systems.
\newblock {\em J. Math. Phys.}, 59(2):023504, 02 2018.

\bibitem{Note5}
For general $N$, if the zero modes appear $\protect \mathit {only}$ in the
  diagonal reduced Liouvillians and are unique, the degeneracy equals $\protect
  \binom {2N}{N}/(N+1)=(2N)!/[N!(N+1)!]$.

\bibitem{Prosen2012}
Toma{\ifmmode \check{z}\else \v{z}\fi{}} Prosen.
\newblock $\mathbb{P}\mathbb{T}$-symmetric quantum {L}iouvillean dynamics.
\newblock {\em Phys. Rev. Lett.}, 109:090404, Aug 2012.

\bibitem{Prosen2012a}
Toma{\ifmmode \check{z}\else \v{z}\fi{}} Prosen.
\newblock Generic examples of $\mathbb{P}\mathbb{T}$-symmetric qubit (spin-1/2)
  {L}iouvillian dynamics.
\newblock {\em Phys. Rev. A}, 86:044103, Oct 2012.

\bibitem{Sa2023}
Lucas S{\'a}, Pedro Ribeiro, and Toma{\ifmmode \check{z}\else \v{z}\fi{}}
  Prosen.
\newblock Symmetry classification of many-body {L}indbladians: Tenfold way and
  beyond.
\newblock {\em Phys. Rev. X}, 13:031019, Aug 2023.

\end{thebibliography}
 
\end{document}